\documentclass[twocolumn]{aastex631}

\usepackage{xcolor}
\shorttitle{Dynamical Stability and Habitability in the GJ 3293 System}
\shortauthors{Skylar D'Angiolillo \& Stephen R. Kane}
\usepackage{amsmath}

\usepackage{xcolor}
\definecolor{Skylar}{rgb}{0, 0.4, 0.4}
\definecolor{response}{RGB}{0, 102, 204}

\begin{document}

\title{Dynamical Stability and Habitability in the GJ 3293 System}

\author[0000-0001-5592-6220]{Skylar D'Angiolillo}
\affiliation{Department of Earth and Planetary Sciences, University of
  California, Riverside, CA 92521, USA}

\author[0000-0002-7084-0529]{Stephen R. Kane}
\affiliation{Department of Earth and Planetary Sciences, University of
  California, Riverside, CA 92521, USA}


\begin{abstract}

Orbital stability is an important factor in determining planetary habitability, as it plays a major role in terrestrial planet climate evolution and their overall survival within the system. GJ~3293 is a nearby M-dwarf hosting four known companions. Radial velocity measurements provide minimum planetary mass estimates, where the true mass is a function of the orbital inclination. In this work, we perform a stability analysis of the system, identifying stable inclinations, viable masses, and regions where additional terrestrial planets may persist. Our analysis uncovers two dynamically stable configurations at inclinations of $81\degr$ and $88\degr$, corresponding to true masses of $7.695~M_\oplus$ and $7.605~M_\oplus$ for habitable zone (HZ) planet GJ~3293~d, respectively. Applying multiple independent mass-radius relationships to these masses results in radius estimates ranging from $1.710~R_\oplus$ to $2.676~R_\oplus$, consistent with a terrestrial composition, though a volatile-rich composition cannot be ruled out. Injection-recovery simulations, performed using both minimum mass architecture and simulated true mass configurations, largely exclude the presence of additional Earth-mass planets in the HZ of the system. However, stable regions emerge beyond $0.8$~au. As a Habitable Worlds Observatory Preliminary Input Catalog (HPIC) system, GJ~3293 illustrates the importance of dynamical vetting for potential Habitable Worlds Observatory targets. Finally, we encourage the use of dynamical vetting procedures such as ours to aid in the identification of exoplanetary systems that may host stable orbits for potentially habitable worlds. 

\end{abstract}



\section{Introduction}
\label{sec:intro}

With thousands of exoplanetary systems discovered, we have uncovered a wealth of diversity in planetary system architectures \citep{ford2014,winn2015}. These architectures often diverge significantly from that seen within our own Solar System, and understanding the basis for these differences in planet sizes, orbital spacings, and dynamical histories is a central goal of planetary science \citep{martin2015b,horner2020b,raymond2020a,kane2021d}. While missions like Kepler \citep{borucki2010a,borucki2016} and the Transiting Exoplanet Survey Satellite \citep{ricker2015} have targeted transiting Earth-like exoplanets, the planet size regime spanning super-Earths to mini-Neptunes is also of particular interest \citep{benneke2013,luger2015a,moran2020}, especially for those that lie within the Habitable Zone (HZ) of their systems \citep{kasting1993a,kane2012a,kopparapu2013a,kopparapu2014,kane2016c,hill2018,hill2023}. These planets lie at the boundary between rocky, potentially habitable worlds and gas-rich bodies unlikely to support life \citep{pierrehumbert2023}.

Although many terrestrial exoplanet discoveries originate through the transit method, the radial velocity (RV) method explores the vast non-transiting regime, and Extreme Precision Radial Velocity (EPRV) surveys are a powerful means to detect and study low-mass exoplanets \citep{fischer2016,gupta2024d}. EPRV surveys can provide minimum masses for non-transiting systems, which are abundant, and also provide Keplerian orbital parameters, which inform system architectures \citep{ford2014}. One system identified through such surveys is GJ~3293 \citep{astudillodefru2015}, which consists of a nearby M-dwarf (M2.5 V, $\sim 0.42 M_{\odot}$, $\sim$20~pc) and four known planetary companions \citep{astudillodefru2017b}. Two of these planetary companions, GJ~3293~b and GJ~3293~d, have orbits that are located in the HZ of the system. While GJ~3293~b is a massive planet, GJ~3293~d is on the cusp of the terrestrial and mini-Neptune mass boundary ($M_p = 7.60 M_\oplus$). However, because RV measurements only provide minimum masses, it remains unknown whether GJ~3293~d is consistent with a rocky composition, as establishing the inclination of these planets is necessary to determine their true mass.

Here, we perform a dynamical analysis of the GJ~3293 system using REBOUND N-body simulations \citep{rein2012a} to evaluate the long-term stability, constrain planetary masses, and determine whether there is a terrestrial planet present in the HZ of the system. In Section \ref{sec:architecture} we outline the GJ~3293 system properties, including the system architecture and HZ boundaries. Section~\ref{sec:dynamics} describes our two-phase analysis, including an inclination-sweep used to constrain the most stable inclination of the system and an injection-recovery analysis used to determine if any additional terrestrial planets could maintain stable orbits. The implications of our results are discussed in Section~\ref{sec:discussion}, and concluding remarks are provided in Section~\ref{sec:conclusions}.


\section{Science Motivation}
\label{sec:motive}
As exoplanet measurement techniques advance, so too does our ability to characterize the intrinsic and orbital properties of exoplanetary systems. One of the leading goals of the  Astro2020 and Origins, Worlds, and Life (OWL) Decadal Surveys is to further the search for potentially habitable worlds beyond Earth \citep{OWL2023, ASTRO2021}. In order to address these goals, exoplanet searches are increasingly focused on terrestrial planets in the HZ of their host stars. However, target selection must also address the dynamical nature of planetary systems, as a stable orbit is a prerequisite for habitability \citep{menou2003a,kopparapu2009,dvorak2010,carrera2016}. Although the stellar host dominates the gravitational influence within a planetary system, massive planetary bodies may shape the orbits of these terrestrial targets \citep{levison2003a,childs2019,kane2019e}, and also fundamentally alter the distribution of smaller planetary bodies and volatiles \citep{obrien2018,raymond2017b}. Massive planets, like Jupiter in our own Solar System, are known to drive resonances that both determine where stable orbits exist and destabilize orbits over time \citep{morbidelli2012a,winn2015,kane2023c}. Therefore, it is vital to assess the dynamical effects of massive planets when considering the overall habitability of a planetary system.

The need for this dynamical vetting is heightened in preparation for the upcoming Habitable Worlds Observatory (HWO) mission \citep{dressing2024,kane2024d}. HWO, slated to launch in the 2040s, will be a space-based telescope dedicated to searching for potential signs of life on planets beyond our solar system. Specifically, HWO will directly image planets in the HZ of their host stars in an attempt to identify biosignatures. While initial target lists, such as HPIC, prioritize systems based on observability criteria like stellar brightness, distance, and angular separation, they do not account for dynamical instabilities caused by massive planets within these systems \citep{tuchow2024}.

GJ~3293 is one of the $\sim$13,000 stars in HPIC. While thousands of stars have been identified as potential HWO targets, only a fraction of them are known exoplanet hosts. GJ~3293 is an ideal candidate for assessing the effects of massive planets on HZ stability because the compact system contains two massive planets among the four known within the system \citep{astudillodefru2017b}. Notably, massive planet GJ~3293~b shares the HZ with a planet on the cusp of the terrestrial/mini-Neptune mass boundary, GJ~3293~d. Because the GJ~3293 planets were detected via the RV method, their measured masses are minimum masses, and their true masses depend on the orbital inclination of the system. Placing constraints on the inclination of the system, and therefore the true masses of the planets, will improve our understanding of their planetary compositions, which is particularly useful for planets on the cusp of two different mass regimes, such as GJ~3293~d.

Since no transits of GJ~3293 have been observed, and transit probabilities lie between 0.5\% and $2.3 \%$ \citep{astudillodefru2017b}, dynamical analysis currently provides the only means for constraining the orbital inclination of this system. Furthermore, an Earth-mass planet in the OHZ of GJ~3293 (0.1210–-0.3146~au), assuming a circular orbit and edge-on inclination, would produce an RV semi-amplitude of only $ 0.246-0.397$~m/s, which is well below the $2.78$~m/s standard deviation of the observed minus calculated residuals from the discovery data \citep{astudillodefru2017b} and current RV facilities \citep{fischer2016,burt2026}. The corresponding signal-to-noise ratio ($SNR = \frac{K}{\sigma} \times \sqrt{\frac{N}{2}}$) would fall between $0.898$ and $1.448$ for 206 RV observations, which is below the $SNR > 3$ detection threshold adopted by \cite{astudillodefru2017b}. Therefore, an Earth-mass planet in the HZ of GJ~3293 would not have been detected in the current observational data, and indeed $\sim$900--2300 observations would be required (assuming the current standard deviation applies) in order to achieve the necessary S/N value. Thus, a dynamical analysis of the system is currently the most viable method to determine where stable terrestrial planet orbits exist.

In addition, GJ~3293 presents a dynamically interesting case for assessing the effects of massive planets on the survival of terrestrial planet orbits. Planets b and c are near a third-order 4:1 mean-motion resonance \citep{sansottera2019} (see Table~\ref{tab:MMR_SMA}), and the discoverers noted that the system's hierarchical structure warrants dynamical analysis \citep{astudillodefru2015}.  
While \cite{astudillodefru2017b} did perform a 1~Myr dynamical integration of the published fit, including the use of the minimum masses, the long-term stability and the effects of system inclination have yet to be validated.
Furthermore, planets near resonance can be highly sensitive to planetary masses and orbital parameters, which may result in them experiencing destabilizing orbital dynamics. These factors underscore the importance of a dynamical analysis of this system, specifically locating regions where stable orbits may exist. In the context of HWO target selection GJ~3293 is a compelling system not only for constraining the composition of planet~d, but also for furthering our understanding of how the presence of massive planets shapes where stable orbits may exist within the HZ. This work will fill gaps in the existing literature by performing the dynamical analysis of the GJ~3293 system. The inclination-sweep will identify viable orbital inclinations for the system, and therefore place meaningful constraints on planet masses and compositions. The injection-recovery analysis will also identify locations of stable orbits and uncover whether or not an Earth-mass planet could be present in the HZ.


\section{System Architecture and Habitable Zone}
\label{sec:architecture}

The GJ~3293 system consists of four known planets orbiting an M2.5 dwarf star, with a mass of $0.42~M_{\odot}$, a radius of $0.404 \pm 0.027~R_{\odot}$, and an effective temperature of $3466 \pm 49$~K \citep{astudillodefru2017b}. The stellar properties for GJ~3293 are shown in detail in Table~\ref{tab:stellar_parameters}. These stellar parameters yield HZ boundaries of 0.1533--0.2983~au for the conservative limits (runaway greenhouse to maximum greenhouse; CHZ) and 0.1210--0.3146~au for the optimistic boundaries (recent Venus to Early Mars; OHZ), as described by \citet{kopparapu2014} and \citet{kane2016c}.

\begin{table}[]
    \centering
    \caption{Stellar parameters for GJ 3293 taken from \citet{astudillodefru2017b}.}
    \begin{tabular}{lccccccc}
        \hline\hline
        Parameter & Value\\
        \hline
        Spectral Type  &  M2.5\\
        Effective Temperature (K) & $3466 \pm 49$\\
        Stellar Mass ($M_{\odot}$) & 0.42\\
        Stellar Radius ($R_{\odot}$) & $0.404 \pm 0.027$\\
        Stellar Luminosity ($log_{10}(L_{\odot})$) & $-1.66^{+0.11}_{-0.04}$\\
        Stellar Metallicity (dex) & $0.020\pm0.090~[Fe/H]$\\
        Distance (pc) & $20.1903\pm0.0216$\\
        V-band Magnitude & $11.945\pm0.037$\\
        
    \end{tabular}
    \label{tab:stellar_parameters}
\end{table}

\citet{astudillodefru2017b} derived minimum mass estimates and semi-major axes for the four planets in the GJ 3293 system, reported in Table~\ref{tab:planetary_parameters}. The system hosts two giant planets, GJ~3293~b and GJ~3293~c, whose orbital periods place them near a 4:1 mean motion resonance (MMR) \citep{sansottera2019}. The orbit of GJ~3293~c sits outside the HZ, but with an eccentricity that brings it close to the outer edge of the OHZ during periastron. GJ~3293~b lies within the inner OHZ with a slightly elliptical orbit. In addition to the giant planets, there are two less massive planets in the system: GJ~3293~e and GJ~3293~d. GJ~3293~e orbits interior to the HZ, close to the star, on a slightly elliptical orbit, while GJ~3293~d lies firmly within the CHZ on a moderately eccentric orbit (Table~\ref{tab:planetary_parameters}). 

\begin{table}[h!]
    \centering
    \caption{ Planetary parameters for the GJ~3293 system \citep{astudillodefru2017b}.}
    \label{tab:planetary_parameters}
    \begin{tabular}{lccc}
        \hline\hline
        Planet & $M \sin i$ & Semi-major axis (au) & Eccentricity \\
        \hline
        e & $3.28 \pm 0.64$  & $0.08208^{+0.00003}_{-0.00004}$ & $0.21^{+0.20}_{-0.14}$ \\
        b & $23.54^{+0.88}_{-0.89}$ & $0.14339 \pm 0.00003$ & $0.06 \pm 0.04$ \\
        d & $7.60 \pm 1.05$  & $0.19394^{+0.00017}_{-0.00018} $ & $0.12^{+0.13}_{-0.09} $ \\
        c & $21.09^{+1.24}_{-1.26}$ & $0.36175^{+0.00048}_{-0.00047}$ & $0.11^{+0.10}_{-0.08}$ \\
        \hline
    \end{tabular}
\end{table}

\begin{figure}
    \centering
    \includegraphics[width=0.9\linewidth]{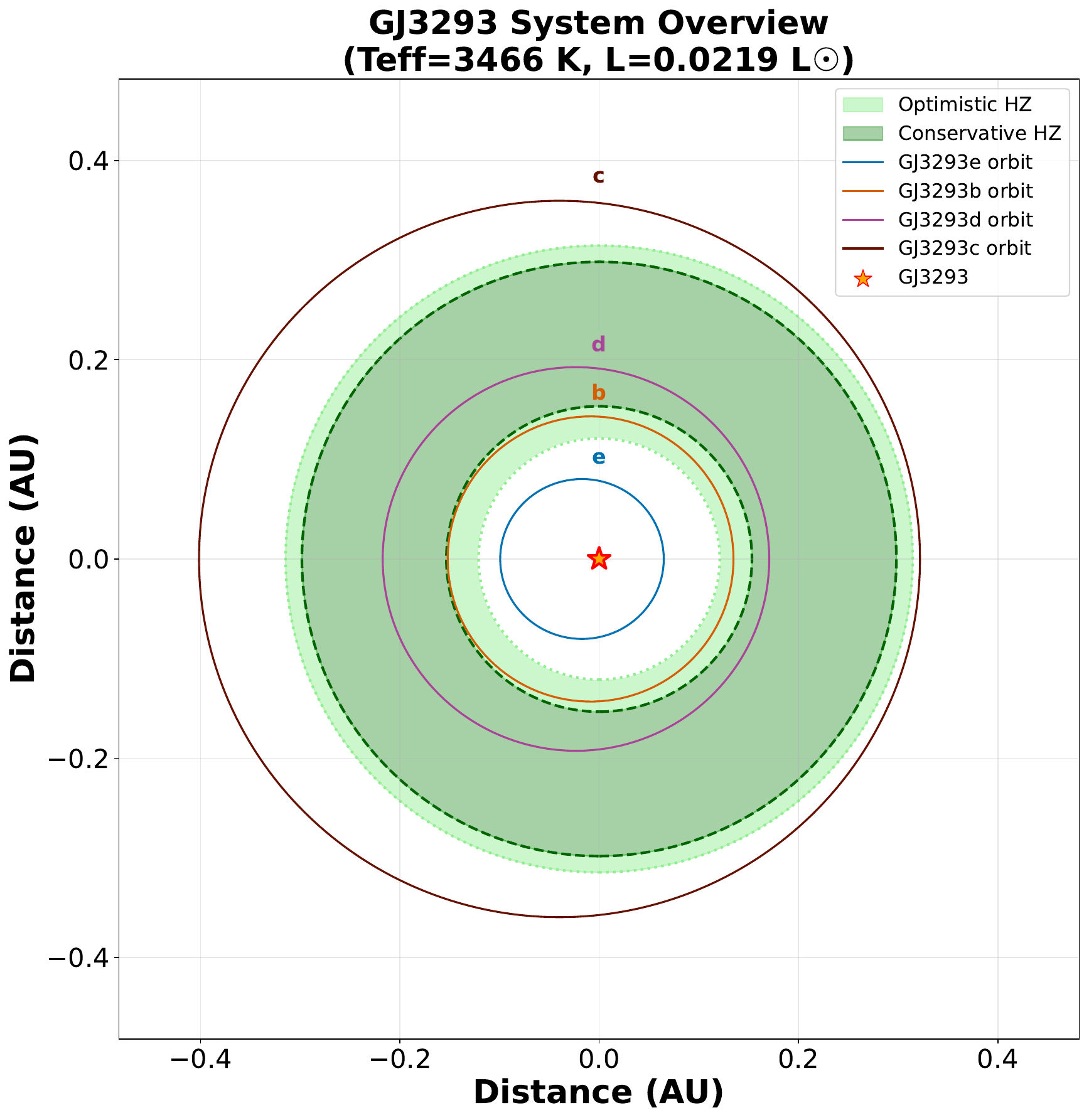}
    \caption{Overview of the GJ~3293 system. The optimistic and conservative HZ are represented by the light green and dark green regions, respectively. The orbits of the four known planets: GJ~3293~e (blue), GJ~3293~b (orange), GJ~3293~d (pink), and  GJ~3293~c (brown) are each represented by an annulus.}
    \label{fig:HabZone}
\end{figure}

The overall architecture of the GJ~3293 system, along with the extent of the HZ, are depicted in Figure~\ref{fig:HabZone}. This nearby M dwarf lies at a distance of $20.1903 \pm 0.0216$~pc and has a $V$ magnitude of $11.945 \pm 0.037$ (see Table~\ref{tab:stellar_parameters}), making it a promising target for follow-up observations. Moreover, the minimum mass estimate of GJ~3293~d places it near the boundary between terrestrial planets and mini-Neptunes, wherein the nature of the planets composition and structure may drastically differ. A mass of $10~M_\oplus$ is considered the maximum mass of super-Earths, however mini-Neptunes may have minimum masses below this threshold if they are able to accrete a significant gaseous envelope \citep{santos2008,parc2024}. This potentially rocky composition, coupled with its location in the HZ, makes GJ~3293~d a particularly compelling candidate for further study. 

\section{Methodology}\label{sec:methods}
As discussed in Section~\ref{sec:motive}, the GJ~3293 planets were detected using the RV method. Because RV measurements only detect planet-induced stellar motion along the observer's line of sight, the semi-amplitude constrains $M_{p, true}\sin i$ rather than just the true planetary mass, where $i$ is the inclination of the planetary orbit relative to the plane of the sky. The resulting observed planetary mass assumes an edge-on ($90\degr$) geometry and represents minimum masses.  
The RV semi-amplitude (K) is given by \citet{lovis2010}:
\begin{equation}
    K = \sqrt{\frac{G}{1-e^2}} \cdot M_{p,true}\sin i \cdot (M_{\star}+M_{p,true})^{-1/2} \cdot a^{-1/2}
\label{eq: RV_amp}
\end{equation}
where $e$ represents eccentricity, $M_{\star}$ represents the stellar mass, $M_{p, true}$ represents the planetary companion mass, and $a$ represents the planet's semi-major axis. 
Because the mass of the star is significantly greater than that of the planet we can approximate $(M_{\star} + M_{p, true})^{-1/2}$ to $M_{\star}^{-1/2}$. Therefore, Equation~\ref{eq: RV_amp} simplifies to 
 \begin{equation}
    K \approx \sqrt{\frac{G}{(1-e^2) \cdot M_{\star} \cdot a}} \cdot M_{p, true}\sin i
\label{eq: RV_amp_approx}
\end{equation}
The equation for the true planetary mass based on scaling the observed minimum mass by $\sin i$ is as follows:
\begin{equation}
    M_{p, true}= \frac{M_{p,obs}}{\sin i}
\label{eq: mass scaling}
\end{equation}
If we substitute the true mass scaling into the semi-amplitude equation we get
\begin{equation}
\begin{split}
    K &\approx \sqrt{\frac{G}{(1-e^2) \cdot M_{\star} \cdot a}} \cdot \left(\frac{M_{p,obs}}{\sin i}\right)\sin i \\
      &\approx \sqrt{\frac{G}{(1-e^2) \cdot M_{\star} \cdot a}} \cdot {M_{p,obs}}
\end{split}
\end{equation}
In a Keplerian fit, the orbital period, eccentricity, argument of periastron, and RV semi-amplitude are derived or directly measured from the RV signal. Semi-major axis is computed from the orbital period and stellar mass using Kepler's third law (assuming $M_{\star} \gg M_{p, true}$). Together, these quantities only constrain $M_{p, obs} = M_{p, true} \sin i$. Scaling the true planetary masses as a function of inclination, while holding all other orbital elements fixed, will produce the same semi-amplitude and Keplerian fit to the RV data. This allows for dynamical simulations to  sweep through all possible inclinations to constrain the inclination in RV-detected systems \citep{kane2014d, laughlin2001, rivera2001, tan2013}.

We do this by simulating the system architecture using REBOUND \citep{rein2012a} and scaling the true mass of the planets and the orbital inclination of the system using the relation defined in Equation~\ref{eq: mass scaling}.
While \cite{astudillodefru2017b} integrated the published configuration for 1 Myr using GENGA \citep{grimm2014}, our analysis will extend this stability analysis to 100 Myr timescales and across the full range of orbital inclinations. We sweep through inclinations from $1\degr$ to $90\degr$ in $1\degr$ increments, with the $90\degr$ case representing the edge-on configuration that the observed minimum mass measurements assume. All four planetary orbits are assumed to be coplanar, so varying the inclination parameter governs the mass scaling of the whole system simultaneously (see Table~\ref{tab:true_masses}). Note that the range of computed true masses at stable inclinations listed in Table~\ref{tab:true_masses} fall well within the minimum mass uncertainties given by \citet{astudillodefru2017b} (see Table~\ref{tab:planetary_parameters}). The planets begin their orbits at periastron and were integrated for 100~Myr, with a $0.4$ day timestep, using the WHFast integrator \citep{rein2015c}. Orbital elements (semi-major axis, eccentricity, and inclination) were recorded at 100,000 snapshots per simulation. Simulations were terminated early if the planet was effectively ejected from the system ($e \geq 1$ or $a \geq 100$~au) or collided with the host star ($a \leq 0.003$~au). Given the compact nature of the M-dwarf system, and that the orbit of the outermost planet does not exceed $\approx 0.402$~au at apastron, $100$~au serves as reasonable ejection criteria. If a simulation completes the entire integration, it is considered dynamically stable on 100 Myr timescales. A system that remains dynamically stable represents a physically plausible inclination for the system and therefore informs the possible true masses of the GJ~3293 planets. This is particularly interesting for HZ planet GJ~3293~d ($M_p \sin i = 7.60~M_{\oplus}$), whose minimum mass is right on the cusp of the terrestrial/mini-Neptune boundary.

In addition to identifying viable inclinations, we are also interested in determining how the massive planets in the GJ~3293 system constrain where additional stable orbits may exist. To test this, we perform injection-recovery simulations, which is a well known method for mapping where dynamically viable orbits exist within and beyond the HZ \citep{kane2025b,kane2024c,li2026}. A test planet ($M_p = 1~M_\oplus$) was injected at 2,000 uniformly spaced semi-major axis intervals from 0.025~au to 1~au in increments of $4.875 \times 10^{-4}$ ~au. The range spans the entire HZ, as well as semi-major axes interior to GJ~3293~e and beyond the orbit of GJ~3293~c. We use an Earth-mass test planet because we are specifically interested in determining where terrestrial planet orbits are excluded due to the presence of more massive planets and where these regions of instability end.  

Following common practice for dynamic injection-recovery simulations, we injected the test planet into the existing architecture of the four-planet system on a circular orbit ($e = 0$) \citep{kane2025b,li2026,kane2024d}. By adopting circular orbits for the test planet, we center stability on semi-major axis while considering the most dynamically favorable orbital configurations, as circular orbits minimize close approaches with known planets. Consequently, regions where circular orbits go unstable are expected to remain unstable for eccentric orbits. Therefore, the stable regions identified by this injection-recovery analysis represent the upper limit on where terrestrial planet orbits could persist. Each configuration was then integrated for 10~Myr using the WHFast integrator \citep{rein2015c}. The system architecture was constructed using the planetary mass and orbital parameters defined by \citet{astudillodefru2017b}. A timestep of 0.2 days was chosen to resolve the periastron passage of the innermost planet. Orbital elements (semi-major axis, eccentricity, and inclination) were recorded at 100,000 snapshots per simulation. A simulation was terminated early if the test planet was ejected or accreted into the host star, using the same stability criteria as outlined for the inclination-sweep simulations. Semi-major axes where the test planet survives the full integration are identified as dynamically stable, indicating regions where an additional Earth-size planet may possibly exist. Note that we do not consider the stability of the known planets within the system since they are considerably more massive than the injected planet.

\begin{deluxetable*}{lcccccccccccccccccc}
\tablecaption{Mean Motion Resonance Locations for the GJ 3293 planets (au)\label{tab:MMR_SMA}}
\tablehead{
\colhead{Planet} &
\colhead{9:2} &
\colhead{4:1} &
\colhead{7:2} &
\colhead{3:1} &
\colhead{5:2} &
\colhead{7:3} &
\colhead{2:1} &
\colhead{3:2} &
\colhead{7:5} &
\colhead{5:7} &
\colhead{2:3} &
\colhead{1:2} &
\colhead{3:7} &
\colhead{2:5} &
\colhead{1:3} &
\colhead{2:7} &
\colhead{1:4} &
\colhead{2:9}
}
\startdata
GJ 3293 e & 0.030 & 0.033 & 0.036 & 0.039 & 0.045 & 0.047 & 0.052 & 0.063 & 0.066 & 0.103  & 0.108 & 0.130 & 0.144 &  0.151 & 0.171 &  0.189 & 0.207 & 0.224\\
GJ 3293 b & 0.053 & 0.057 & 0.062 & 0.069 & 0.078 & 0.082 & 0.090 & 0.109 & 0.115 & 0.179 & 0.188 & 0.228 & 0.252 &  0.264 & 0.298 & 0.331 & 0.361 & 0.391 \\
GJ 3293 d & 0.071 & 0.077 & 0.084 &  0.093 & 0.105 & 0.110 & 0.122 & 0.148 &  0.155 &  0.243 &  0.254 & 0.308 & 0.341 & 0.357 & 0.403 &  0.447 & 0.489 & 0.529 \\
GJ 3293 c &  0.133 & 0.144 & 0.157 & 0.174 & 0.196 &  0.206 &  0.228 & 0.276 &  0.289 &  0.453 &  0.474 & 0.574 & 0.636 & 0.666 & 0.753 & 0.834 & 0.912 & 0.986     \\ 
\enddata
\end{deluxetable*}


\section{Dynamical Analysis}
\label{sec:dynamics}

Here we describe the N-body simulation methodology and present the results of the dynamical analysis.


\subsection{Stability as a Function of Inclination}
\label{sec:inclination}

\begin{table}[h!]
    \centering
    \caption{Minimum and true masses of the GJ 3293 planets. Minimum masses ($M \sin i$) are taken from \citet{astudillodefru2017b}. True masses are computed as $M_{p,true} = M_{p,obs} / \sin i$ for the two 
    inclinations found to be dynamically stable in our N-body simulations.}
    \label{tab:true_masses}
    \begin{tabular}{lccc}
        \hline\hline
        Planet & $M \sin i$ & $M_{\rm true}\ (i = 81^{\circ})$ & $M_{\rm true}\ (i = 88^{\circ})$ \\
               & ($M_\oplus$) & ($M_\oplus$) & ($M_\oplus$) \\
        \hline
        e & $3.28$  & $3.321$ & $3.282$ \\
        b & $23.54$ & $23.833$ & $23.554$ \\
        d & $7.60$  & $7.695$ & $7.605$ \\
        c & $21.09$ & $21.353$ & $21.103$ \\
        \hline
    \end{tabular}
\end{table}

\begin{figure*}
    \centering
    \includegraphics[width=\linewidth]{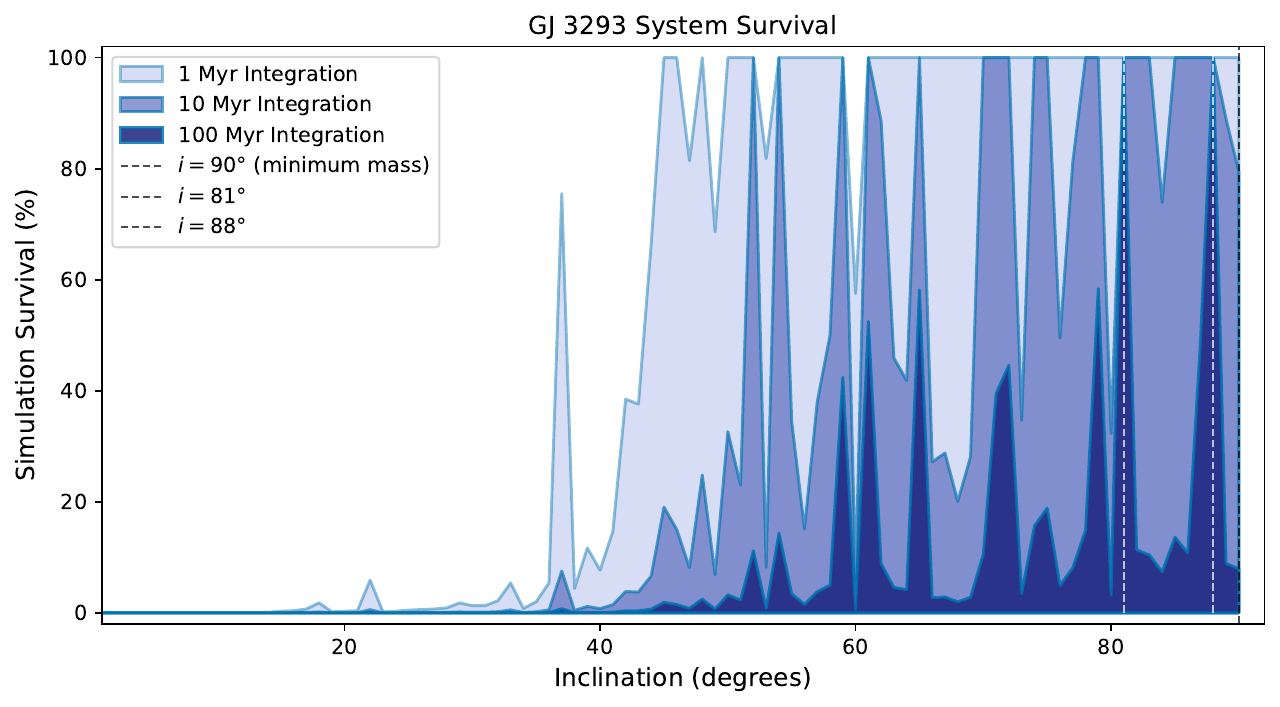}
    \caption{Results of the inclination sweep visualized by percent simulation survival (y-axis) as a function of inclination (x-axis). An inclination of $90\degr$ is highlighted by a vertical dashed line. The light blue region represents the simulation survival at each inclination during the first Myr of the simulation integration, the medium blue region depicts the first 10~Myr of the integration, and the darkest blue region represents simulation survival during the full 100 Myr integration. While multiple inclinations above $40^\circ$ show 100\% simulation survival during the first 1--10~Myr, only two inclinations ($81^\circ$ and $88^\circ$) result in configurations that remain stable for the full 100 Myr integration.}
    \label{fig:100Myr_Inc_Survival}
\end{figure*}

\begin{figure}
    \centering
    \includegraphics[width=\linewidth]{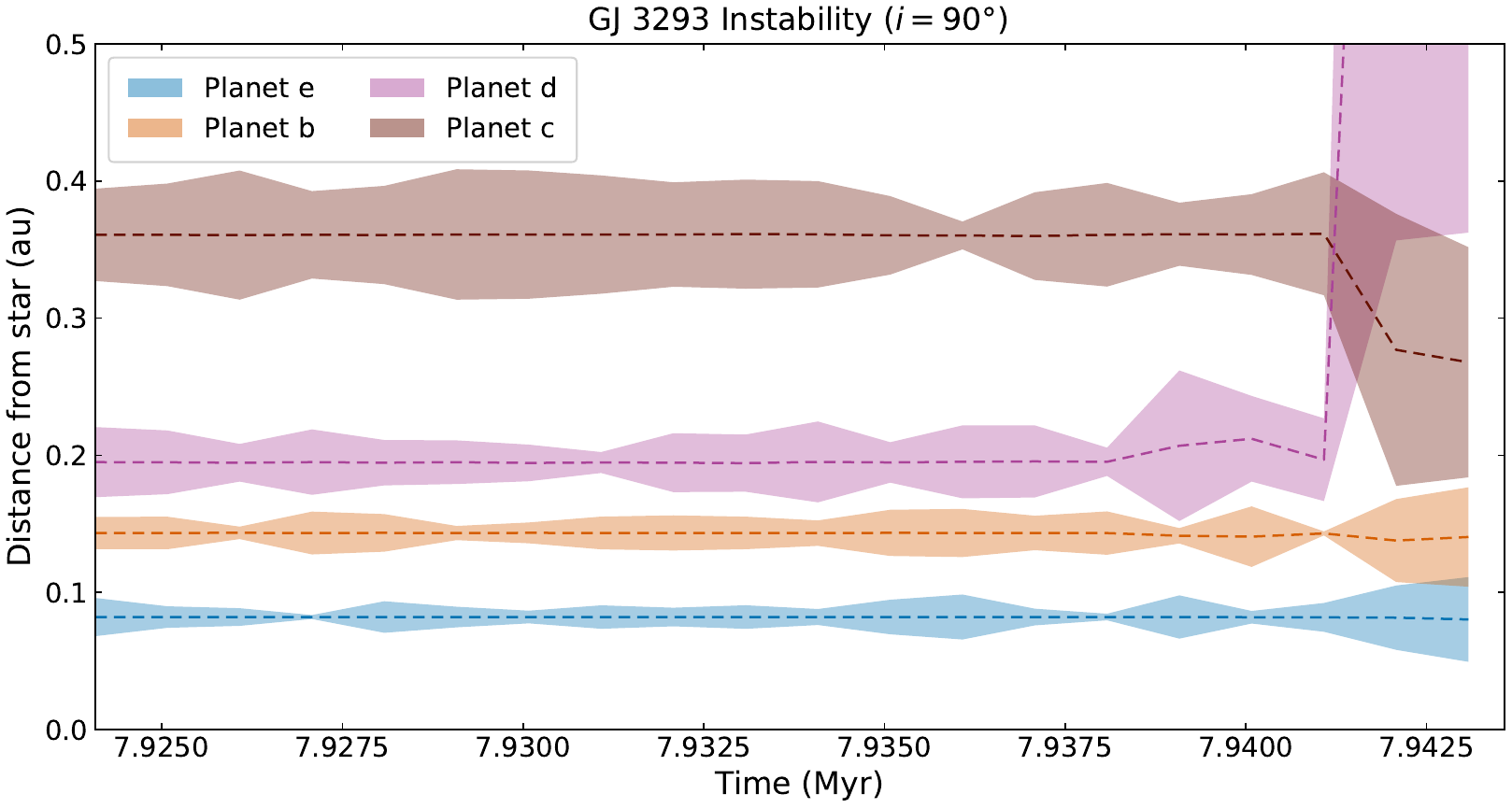}
    \caption{Visualization of the instability at 90 degrees for the inclination sweep simulation. The x-axis shows the time (in Myr) capturing the last few snapshots before the simulation goes unstable. The y-axis represents the distance from the host star (in au) with a separate line depicting the orbit of each known planet in the system: planet e (blue), planet b (orange), planet d (pink), and planet c (brown). The shaded regions indicate the range of star-planet separations when accounting for the eccentricity of each planetary orbit. Towards the end of the simulation we see orbit crossing between planets d and c, as well as overlap between planets e and b.}
    \label{fig:90degree_Instability}
\end{figure}

Our N-body analysis reveals the sensitivity of the GJ~3293 system architecture to orbital inclination. Figure~\ref{fig:100Myr_Inc_Survival} depicts the results of our inclination-sweep with simulation survival shown as a function of inclination. Inclinations that produce a 100\% survival rate for the entire integration time are considered stable. While multiple inclinations greater than $40\degr$ are stable for the 1 Myr duration (light blue), only two inclinations, $i = 81\degr$ and $i = 88\degr$, remain stable for the full 100~Myr integration, which are highlighted in Figure~\ref{fig:100Myr_Inc_Survival} with vertical dashed lines. While these inclinations resulted in configurations of the GJ~3293 system that survived the full integration, the edge-on configuration ($i = 90\degr$) representing the minimum mass case, resulted in instability over the 100 Myr integration, which emphasizes the need for constraints on the inclination of the system. Figure~\ref{fig:90degree_Instability} visualizes the final snapshots of the $i = 90\degr$ inclination-sweep simulation, showing the semi-major axes of the planets (dashed lines) and the ranges of star-planet separations when accounting for eccentricity (shaded regions). The instability of the system becomes quickly apparent, particularly with the orbit crossings of planets d and c. In addition, the overlap of the shaded regions for planets e and b indicates that those orbits experience overlap, as the apastron of planet e becomes larger than the periastron of planet b.


\subsection{Stability within the Habitable Zone}
\label{sec:injection}


\begin{figure*}
    \centering
    \includegraphics[width=\linewidth]{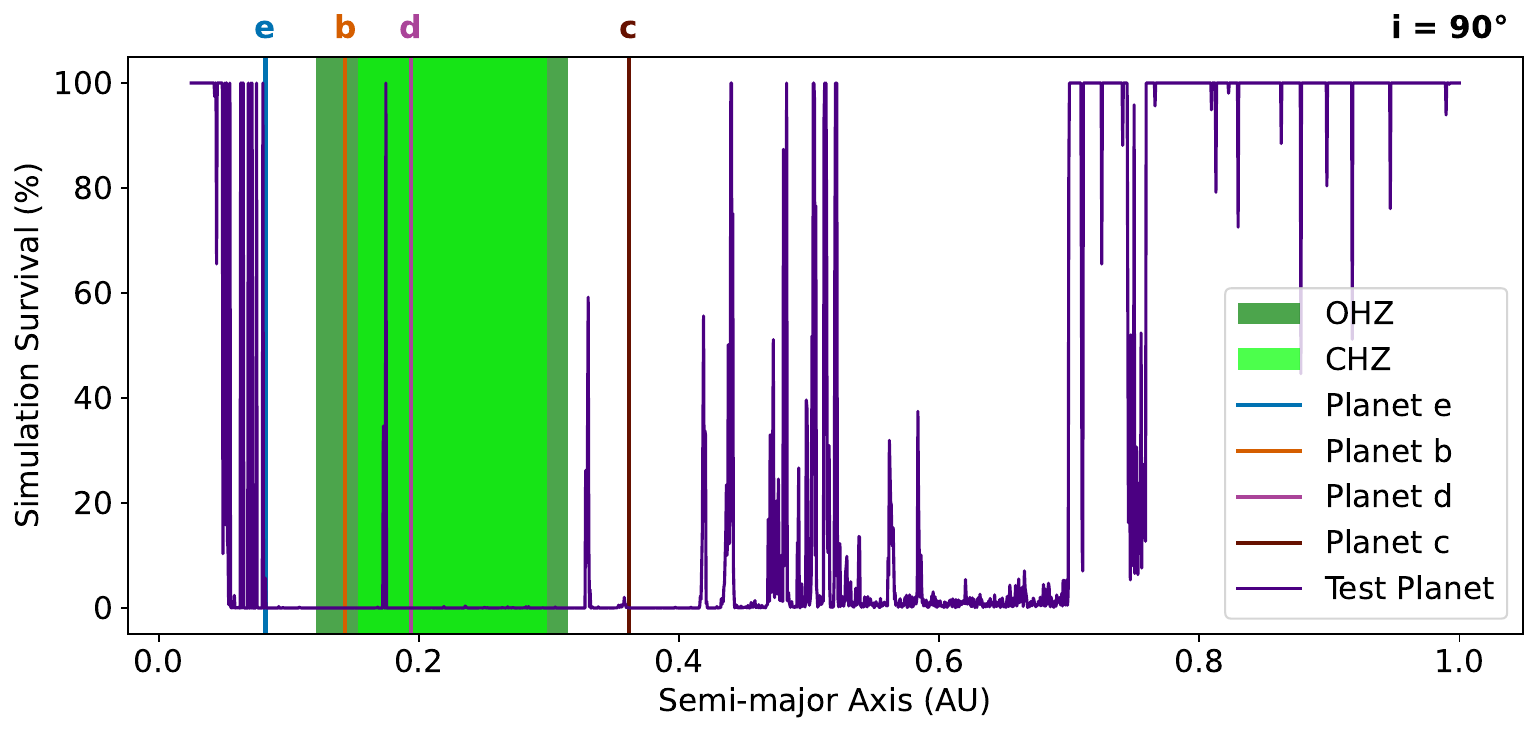}
    \caption{Survival of the test planet (dark purple) as a function of semi-major axis. The semi-major axes of the four known planets in the system are denoted by vertical lines: GJ~3293~e (blue), GJ~3293~b (orange), GJ~3293~d (pink), and  GJ~3293~c (brown). The optimistic and conservative HZ are represented by the dark green and light green regions, respectively. This survival function represents the GJ~3293 system configuration defined by \citet{astudillodefru2017b}, wherein planetary masses reflect minimum RV-derived mass estimates.}
    \label{fig:Injection_Recovery_Survival_OG}
\end{figure*}

Our injection-recovery analysis reveals that stable orbits may persist in the GJ~3293 system beyond $0.8$~au (Figure~\ref{fig:Injection_Recovery_Survival_OG}). We first test the $i = 90$~\degr case, which represents the edge-on configuration that the published RV fit assumes \citep{astudillodefru2017b}. The HZ is mainly unstable, with one tenuous peak in stability located at 0.175~au. While the short timestep was able to resolve this discrete region of stability, it is more likely that this peak is an artifact corresponding to near second-order resonant locations with planets GJ~3293~b and GJ~3293~c, with planet b having a resonance location of 5:7 at 0.179~au and planet c having a resonance location of 3:1 at 0.174~au (see Table~\ref{tab:MMR_SMA}). Furthermore, it is unlikely that this extremely narrow window is actually representative of stable orbits, as wider regions of stability are not present until beyond $0.8$~au in the semi-major axis parameter space.

We repeat the injection-recovery analysis using the true-mass configurations at the two stable inclinations ($81\degr$ and $88\degr$) identified in Section~\ref{sec:inclination}. These additional simulations used the same orbital parameters as described above, but replaced the minimum masses from \citet{astudillodefru2017b} with the scaled true masses (see Equation~\ref{eq: mass scaling}) corresponding to the two stable inclinations. In other words, all other parameters, except for planetary mass and inclination, match those of the original injection-recovery simulation. As with all simulations performed in this work, the simulations were terminated early if the test planet was ejected or collided with the host star. It is worth noting that while the fitted orbital parameters are coupled to planetary masses in multi-planet systems, we are holding orbital elements (other than inclination) constant to perform a stability test of the published coplanar system architecture. Across lower inclinations, and therefore greater planetary masses, the gravitational interactions between planets would impact the RV-fit initial orbital conditions. However, for the specific near edge-on configurations ($81 \degr$ and $88 \degr$) identified as stable in Section~\ref{sec:inclination} the possible true masses are well within the published uncertainties in the RV data (see Table~\ref{tab:true_masses} and Table~\ref{tab:planetary_parameters}). Therefore, keeping these parameters fixed still agrees with the observational data and will allow us to  assess how the new constrained masses affect the dynamical stability architecture of the system compared to the edge-on configuration.

\begin{figure*}
    \centering
    \includegraphics[width=\linewidth]{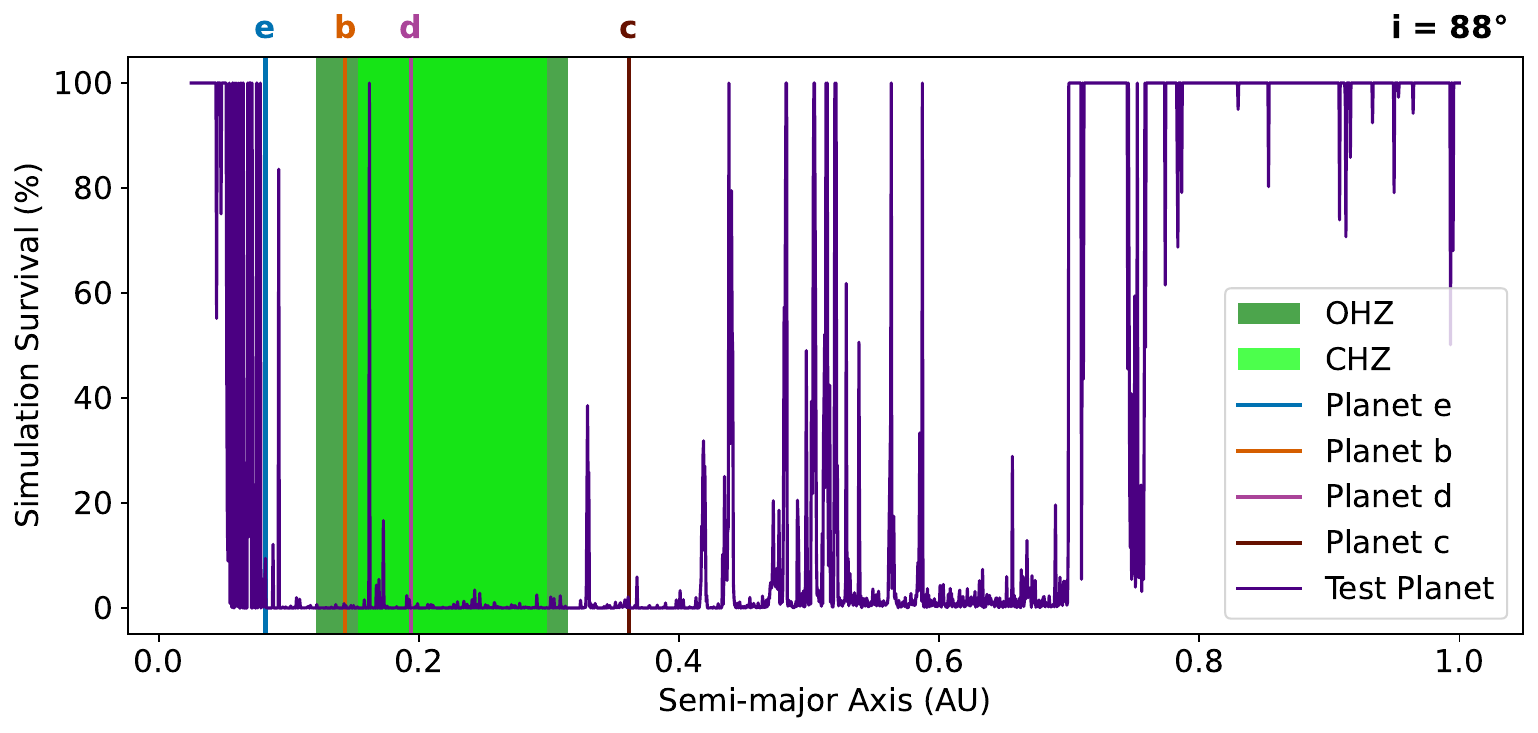}
    \caption{Survival of the test planet (dark purple) as a function of semi-major axis. The semi-major axes of the four known planets in the system are denoted by vertical lines: GJ~3293~e (blue), GJ~3293~b (orange), GJ~3293~d (pink), and  GJ~3293~c (brown). The optimistic and conservative HZ are represented by the dark green and light green regions, respectively. This survival function represents the GJ~3293 system using the masses and inclination associated with the stable $i=88\degr$ configuration uncovered in Section~\ref{sec:inclination}.}
    \label{fig:Injection_Recovery_Survival_88}
\end{figure*}

\begin{figure*}
    \centering
    \includegraphics[width=\linewidth]{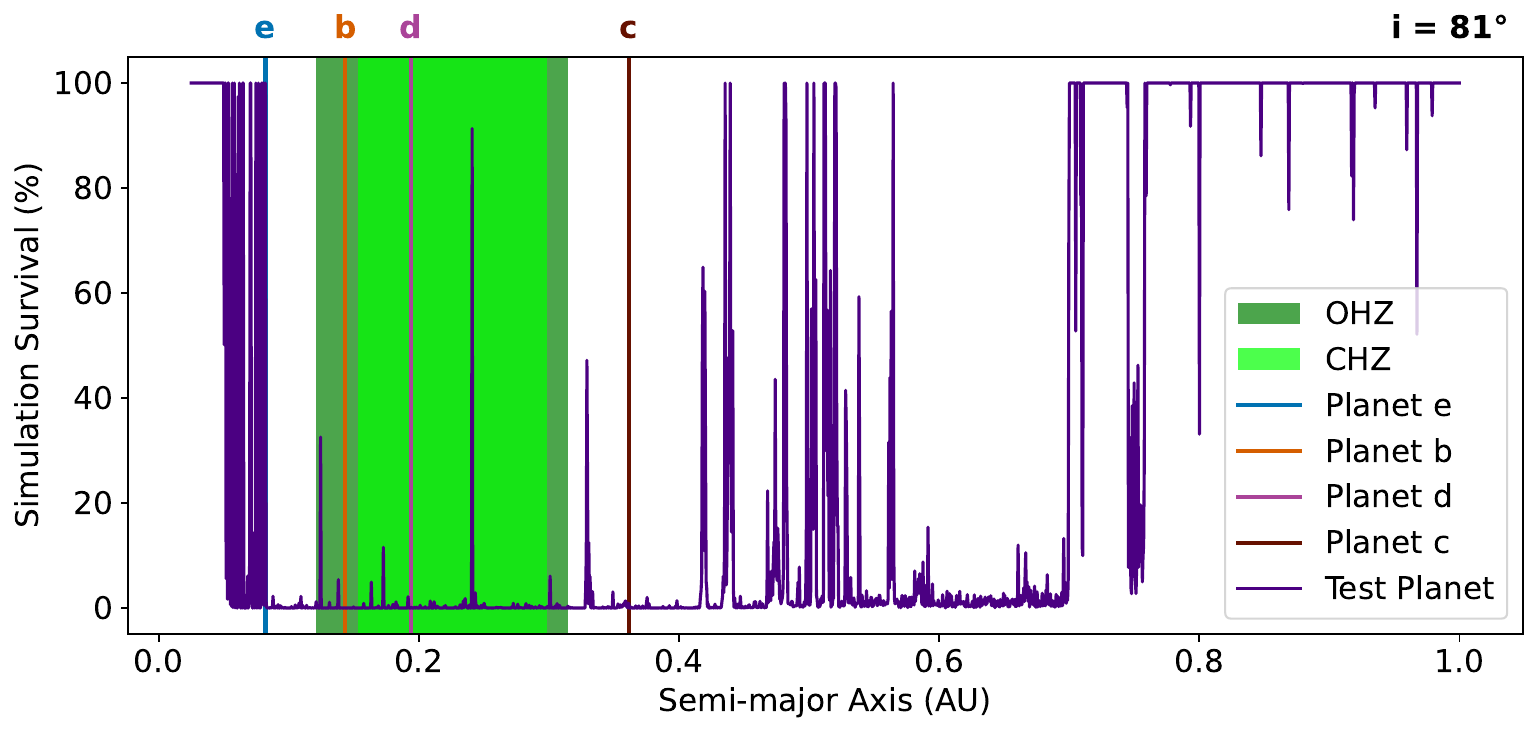}
    \caption{Survival of the test planet (dark purple) as a function of semi-major axis. The semi-major axes of the four known planets in the system are denoted by vertical lines: GJ~3293~e (blue), GJ~3293~b (orange), GJ~3293~d (pink), and  GJ~3293~c (brown). The optimistic and conservative HZ are represented by the dark green and light green regions, respectively. This survival function represents the GJ~3293 system using the masses and inclination associated with the stable $i=81\degr$ configuration uncovered in Section~\ref{sec:inclination}.}
    \label{fig:Injection_Recovery_Survival_81}
\end{figure*}

Since the true mass values do not substantially change across this inclination range, the results of the simulations remain largely the same. In the $i = 88\degr$ configuration case (Figure ~\ref{fig:Injection_Recovery_Survival_88}), we see similar survival results to the edge-on injection-recovery simulation (Figure~\ref{fig:Injection_Recovery_Survival_OG}). The most notable similarity is the continuing trend of instability across the HZ, with stable orbits persisting past 0.8~au. The HZ does retain a tenuous peak in stability; however, it has shifted slightly to  0.162~au. Similarly, the results for the $i=81\degr$ configuration case (Figure~\ref{fig:Injection_Recovery_Survival_81}) also depict instability across the HZ, with  regions of stability solidifying beyond 0.8~au. Notably, the tenuous peak of stability in the HZ region has shifted from its place between planets b and d to 0.241~au. This peak now corresponds to near second-order resonant locations with planet GJ~3293~d, whose 5:7 resonance location is 0.243~au.

Overall, our injection-recovery analysis reveals that the HZ of GJ~3293 is dynamically full, and is largely unstable for any additional Earth-mass planet orbits to persist. However, stable orbits are shown to exist beyond $\sim 0.8$~au in all three configurations of the system.

\section{Discussion}
\label{sec:discussion}


\subsection{Coplanar Configuration}

The dynamic simulations carried out in Section~\ref{sec:inclination} assumed a coplanar configuration for the planets in the GJ~3293 system. Therefore, the inclinations of the planets, and thus their planetary masses, were varied together. While the inclinations for the RV-detected planets in the GJ~3293 system are currently unknown, studies of systems with tightly packed inner planets, such as K2-266, indicate that mutual inclinations remain low despite misalignment with an inner ultra-short period planet \citep{becker2020b}. This aligns with the low mutual inclinations we would expect to see in a system emerging from a protoplanetary disk of gas and dust \citep{lissauer2011b,he2020c,masuda2020a}. Furthermore, the relative coplanarity we observe in the Solar System is replicated in the architecture of many Kepler systems, with some studies finding that over 85\% of planets have mutual inclinations less than $3\degr$ \citep{fang2012f}, while others find that about half of the Kepler M dwarf systems contain multiple planets with low mutual inclinations \citep{ballard2016}. Additionally, \citet{dai2018} shows that longer period transiting planets do not populate the entire range of transiting configurations, indicating that they are more coplanar than expected by random chance. Therefore, for the purposes of this work, modeling GJ~3293 as a coplanar system is a reasonable assumption, and the effects of mutual inclinations, which would open a vast computational parameter space for such a multi-planet system, is deferred to future work.


\subsection{Comment on the Effect of Circularized Orbits}

The instabilities we see at various inclinations for the GJ~3293 system are primarily caused by overlapping planetary orbits, as evidenced by the snapshot taken in the final timesteps of the $90\degr$ simulation (Figure~\ref{fig:90degree_Instability}). The potential for orbit crossing is exacerbated by the eccentric orbits of the GJ~3293 planets. Our simulations used the eccentricities published by \citet{astudillodefru2017b} for each of the known planets in order to preserve the system architecture described in the literature. However, it is worth noting that the sizeable uncertainties on these planetary eccentricities may affect the resulting stability of the system if the full range of possible eccentricities were explored. We further note that the corresponding large uncertainties on the argument of periastron informed our decision to initialize planet locations to periastron. Divergence from these initial starting conditions may produce slightly different outcomes from the stability inferred by our simulations.

To address this, we also performed a supplemental inclination-sweep using circularized orbits. We found that 100\% of simulations with an inclination of at least $10\degr$ remained stable. While these simulations do produce a greater range of stable inclinations, they also support configurations that shift all terrestrial planets in the system firmly into the giant planet mass regime at lower inclinations. Given the compact nature of the system, and observed minimum RV-derived masses, it is unlikely that these results accurately represent the true architecture of the system \citep{shields2016b,rodriguezmartinez2023b}. Moreover, circular orbits are not well-supported for the GJ~3293 system and are inconsistent with the best-fit eccentricities \citep{astudillodefru2017b}. Giant planets are known to have more eccentric orbits \citep{gilbert2025, butler2006}, as are planets that fall within the radius valley between super-Earths and sub-Neptunes \citep{gilbert2025}. Given the presence of two massive planets, plus one that straddles the super-Earth boundary, in the GJ~3293 system, it is more appropriate to assume the published eccentricities rather than circular orbits.


\subsection{System Resonance Structure}

The GJ~3293 system contains an interesting architecture of planets near high-order orbital resonances. For example, planets b and c are located near a 4:1 MMR, identified by \citet{sansottera2019}. We build upon the existing knowledge base by calculating eighteen MMR locations for the GJ~3293 planets (see Table~\ref{tab:MMR_SMA}). These MMR locations, in conjunction with the planetary semi-major axes given in Table~\ref{tab:planetary_parameters}, paint a compelling picture of the resonant structure of the GJ~3293 system. In addition to planets b and c being near a 4:1 MMR, planet b is near a 7:3 MMR with planet e. Planets d and b are near a 3:2 MMR, and planets c and d are near a 5:2 MMR. While these resonances are mostly high-order, it is possible that they form a resonant chain \citep{pichierri2020,delisle2017}. Given the instability we see in the edge-on configuration of this system (see Section~\ref{sec:injection}), it may be the case that the system is right on the edge of stability. Other compact systems, such as TRAPPIST-1, have reached an equilibrium configuration forced by their resonant chain \citep{tamayo2017}. Therefore, we urge further dynamical analysis to determine if GJ~3293 is another case of a system on the edge of stability reaching equilibrium because of its resonant chain configuration. This future work should also investigate the resonant angles between planets near MMR to ascertain whether they are librating or circulating, which can indicate how closely the planets approach an actual resonant configuration \citep{barnes2006a,barnes2006c,kane2014b}.


\subsection{Potential Planetary Composition of GJ~3293~d}

The results of Section~\ref{sec:inclination} demonstrate that the GJ~3293 system is dynamically stable at discrete inclinations of $81\degr$ and $88\degr$. These inclinations result in an estimated true mass for planet d of $7.695~M_\oplus$ and $7.605~M_\oplus$, respectively (Table~\ref{tab:true_masses}). As noted in Section~\ref{sec:methods}, these scaled true masses represent a small range of possible masses that fall within the published uncertainties of the observed minimum masses. Nonetheless, the stability of the system at these specific inclinations sheds light on the range of possible system architectures, and further EPRV observations will help to improve the mass estimates of the system planets.

Various mass-radius relationships have been published in the literature and define transitions between small, intermediate-mass, and giant planets \citep{seager2007,chen2017,muller2024b}. Using the relations defined in Table~\ref{tab:radius_estimates}, we find that the radius of GJ~3293~d may lie between $1.710~R_{\oplus}$ and $2.676~R_\oplus$. While GJ~3293~d is decidedly not a ``small'' planet, its intermediate mass and radius estimates place it within the transition region between rocky and volatile-rich exoplanets \citep{otegi2020}. As planets tend to cluster at radii of approximately $1.3~R_\oplus$ and $2.4~R_\oplus$, the paucity of planets discovered within this radius range, particularly between $1.5~R_\oplus$ and $2.0~R_\oplus$, makes it difficult to determine the exact composition of a planet falling within this radius valley \citep{fulton2017}. However, the planetary mass falling below $10~M_\oplus$ does support a super-Earth composition , as opposed to a planet that has accreted a thick gaseous atmosphere \citep{fortney2007b,lopez2014,otegi2020}. Overall, GJ~3293~d can be considered to be consistent with a terrestrial composition, although a volatile-rich composition cannot be ruled out. 

\begin{table*}[ht]
\centering
\begin{tabular}{|c|c|c|c|}
\hline
Radius Estimating Method & Mass Estimate $7.60 ~M_{\oplus}$ & Mass Estimate $7.605 ~M_{\oplus}$ & Mass Estimate $7.695 ~M_{\oplus}$ \\ \hline
\citet{muller2024b}          &     $2.179 \pm  0.321 ~R_{\oplus}$ &       $2.180 \pm  0.250 ~R_{\oplus}$  &    $2.198 \pm  0.253 ~R_{\oplus}$    \\ \hline
\citet{seager2007}    &     $1.710 \pm  0.106 ~R_{\oplus}$    &      $1.710 \pm  0.087 ~R_{\oplus}$   &        $1.715 \pm  0.087 ~R_{\oplus}$  \\ \hline
\citet{chen2017}          &     $2.646 ^{+1.099}_{-0.780} ~R_{\oplus}$   &      $2.657 ^{+1.093}_{-0.760} ~R_{\oplus}$    &    $2.676^{+1.101}_{-0.765} ~R_{\oplus}$   \\ \hline
\end{tabular}
\caption{Radius estimates for GJ 3293 d based on three different mass-radius relationships: \citet{muller2024b}, \citet{seager2007}, and \citet{chen2017}. The mass of $7.60 ~M_{\oplus}$ is the minimum mass for GJ~3293~d derived by \citet{astudillodefru2017b}, while the mass estimates of $7.605 ~M_\oplus$ and $7.695 ~M_\oplus$ result from the calculated true masses for configurations of $i = 88\degr$ and $i = 81\degr$, respectively (Table~\ref{tab:true_masses}).}
\label{tab:radius_estimates}
\end{table*}


\subsection{HWO Target Selection} 

One of the leading science goals as outlined by the Astro2020 and OWL Decadal Surveys is to find potentially habitable terrestrial planets around nearby stars. Upcoming missions, such as HWO, will target these bodies for direct imaging. While HWO is still in the pre-formulation phase, it is vital that we use this time to assemble a list of viable targets for this mission. Preliminary target lists, such as the Habitable Worlds Observatory Preliminary Input Catalog (HPIC), have compiled potential candidates based on stellar observability parameters \citep{tuchow2024}. While HPIC targets were selected because of their status as nearby bright stars, this catalog lacks information about the planets belonging to these systems. Many of these systems contain giant planets, which constrain where stable orbits may exist within the HZ \citep{kane2024d,kane2024e}. We see that, in the case of the GJ~3293 system, the presence of massive planets largely limits where terrestrial planet orbits may persist in the HZ. This underscores how critical it is that these systems undergo dynamical vetting to ensure that they can host potentially habitable orbits prior to observation.

While dynamical analysis reveals that we are unlikely to find any additional terrestrial planets in the HZ of this system, GJ~3293~d may serve as a potential super-Earth target for HWO. However, the viability of GJ~3293 as a direct imaging target will ultimately depend on the final mission architecture. GJ~3293 is located at a distance of $\sim$20.19~pc, within the 50~pc cutoff established by \cite{tuchow2024}, beyond which the angular size of the HZ would fall within the coronagraph's inner working angle. Because of the compact nature of the system, GJ~3293~d lies at an angular separation of 9.7 mas. Currently, \cite{tuchow2024} estimates that an idealized coronagraph will require targets to have separations greater than 26 mas. Even so, GJ~3293 exemplifies the importance of dynamically vetting HPIC systems prior to their observation, as the presence of massive planets in these systems constrain where stable orbits exist in the HZ. 


\section{Conclusions}
\label{sec:conclusions}

The GJ~3293 system has a fascinating architecture, because it includes multiple massive planets in a compact system, which has largely shaped the stability of the HZ. Being a relatively nearby system, it is an enticing target for numerous kinds of follow-up observations that would serve to further characterize both the star and its planets. However, the unknown inclination of the planetary orbits leads to ambiguity in the planetary masses, which is especially important for those planets that lie within the HZ, as well as assessing the overall dynamical stability of the system.

We have presented the results of simulations that test the dynamical stability of the system over a broad range of possible inclinations. Our inclination sweep performed in Section~\ref{sec:inclination} determined that there are only two configurations, at discrete inclinations of $81\degr$ and $88\degr$, that remain stable on 100~Myr timescales. These inclinations were then used to estimate the potential true masses of the planets in this system, revealing that GJ~3293~d's stable configurations correspond to true masses of 7.605--7.695~$M_\oplus$. Radius estimates for this planet are compiled in Table~\ref{tab:radius_estimates} and range from 1.710--2.676~$R_\oplus$ across three different mass-radius relationships \citep{muller2024b,seager2007,chen2017}. These estimates support a terrestrial composition, although sub-Neptunian compositions cannot be ruled out. Further dynamical analysis of the system, in the form of injection-recovery simulations (Section~\ref{sec:injection}) was performed using both minimum mass estimates from \citet{astudillodefru2017b} and the $81\degr$ and $88\degr$ configurations established in Section~\ref{sec:inclination}. These results show that the system is unlikely to have any additional planets present in the HZ, but stable orbits may exist past 0.8~au, beyond the orbit of the most exterior planet, GJ~3293~c. 

Overall, this work demonstrates that dynamical simulations can provide additional constraints on the masses of RV-detected planetary companions. Although these refined mass estimates better our understanding of the potential compositions of HZ planets in the GJ~3293 system, the simulation results are sensitive to initial conditions and current measurements, and so additional EPRV surveys may further reduce the planetary mass uncertainties and improve the robustness of the simulation results. This is of particular interest as GJ~3293 is included in HPIC as a potential target for the upcoming HWO direct imaging mission. While the placement of GJ~3293~d in the HZ makes it a scientifically interesting target, its angular separation of 9.7~mas may fall within the coronagraph's inner working angle, and its ability to be directly imaged will ultimately depend on the final architecture of HWO. These findings emphasize the importance of dynamically vetting planetary systems ahead of the HWO mission to ensure that system architectures are stable prior to observation, as well as highlighting the most scientifically interesting targets. Therefore, we encourage continued dynamical analysis of promising HWO targets, alongside focused EPRV efforts, to make sure that we are allotting HWO observation time to the most favorable systems.


\section*{Acknowledgements}
We thank the anonymous reviewers for their time, thoughtful consideration, and constructive feedback, which helped improve the quality of this manuscript.
During the preparation of this work, the authors used Opus 5.5 to adapt and optimize the Python scripts used to produce the dynamical simulations and corresponding figures in Section 5. The same LLM was also used to review the entire manuscript for grammar, clarity, and flow. All text, code, and figures were independently verified and edited by the authors, who take full responsibility for the accuracy and originality of the content. This research has made use of the Habitable Zone Gallery at hzgallery.org. The results reported herein benefited from collaborations and/or information exchange within NASA's Nexus for Exoplanet System Science (NExSS) research coordination network sponsored by NASA's Science Mission Directorate.


\software{REBOUND \citep{rein2012a}}


\bibliographystyle{aasjournal}
\bibliography{ref,newref}


\end{document}